\documentclass{article}
\PassOptionsToPackage{numbers}{natbib} 

 \usepackage[dblblindworkshop, final]{neurips_2026}

\usepackage[utf8]{inputenc} 
\usepackage[T1]{fontenc}    
\usepackage{url}            
\usepackage{booktabs}       
\usepackage{amsfonts}       
\usepackage{nicefrac}       
\usepackage{microtype}      
\usepackage{xcolor}         
\usepackage{float}
\usepackage{multirow}
\usepackage{amsmath, amsthm, amssymb, mathtools}
\usepackage{wrapfig}
\usepackage{hyperref}       
\newtheorem{definition}{Definition}[section]
\newtheorem{theorem}{Theorem}[section]
\newtheorem{proposition}{Proposition}[section]

\newtheorem{lemma}{Lemma}[section]

\newcommand{\TV}{\mathrm{TV}}
\newcommand{\KL}{\mathrm{KL}}
\newcommand{\Adv}{\mathrm{Adv}}

\newcommand{\E}{\mathbb{E}}

\newcommand{\V}{\mathcal{V}}

\newcommand{\cD}{\mathcal{D}}
\newcommand{\cE}{\mathcal{E}}
\newcommand{\cC}{\mathcal{C}}

\newcommand{\MIAstar}{\mathrm{MIA}^{*}}
\newcommand{\Pft}{P_{\theta_{\mathrm{ft}}}}
\newcommand{\Ppre}{P_{\theta_{\mathrm{pre}}}}

\usepackage[]{color-edits}
\addauthor{jb}{blue}
\addauthor{mt}{magenta}
\definecolor{chartreuse}{HTML}{288800}

\title{Assessing Data Leakage Risk in Fine-Tuned LLMs via Membership Inference Attacks}
\workshoptitle{Privacy in the Era of Large Opaque Models: Theoretical, Legal and Practical Perspectives, NeurIPS 2026 Workshop}

\author{%
  Mohamed-Jalal BAIM\thanks{This work was done while at IT Group \& RISK, BNP Paribas.}\\
  CMAP, Ecole Polytechnique\\
  \texttt{mohamed.baim@polytechnique.edu} \\
  \And
  Léa DELERIS  \\
  RISK, BNP Paribas \\
  \texttt{lea.deleris@bnpparibas.com} \\
    \And
    Myriam TAMI\\
  Paris-Saclay University, CentraleSupélec, MICS Lab\\
  \texttt{myriam.tami@centralesupelec.fr} \\
  \And
  Mariam BARRY \\
  IT Group, New Tech \& Research, BNP Paribas\\
  \texttt{mariam.barry@bnpparibas.com} \\
  \And
  El-Mahdi EL-MHAMDI \\
  CMAP, Ecole Polytechnique \\
  \texttt{el-mahdi.el-mhamdi@polytechnique.edu} \\
}

\begin{document}

\maketitle

\begin{abstract}
  Fine-tuning large language models (LLMs) on private data enables domain adaptation, but exposes models to data leakage through memorization. Membership inference attacks (MIAs) are the standard tool for measuring this leakage, yet each attack reveals only how much a single adversary can extract from such an opaque model. In this work, we ask a more precise question: how much can the best possible attack reveal? To answer this, we propose two theorems establishing formal upper bounds, at both the sequence and token level, on the data leakage that MIAs can capture against fine-tuned autoregressive LLMs. Our experiments validate these bounds across fine-tuning regimes and reveal how the choice of fine-tuning method structurally shapes data leakage risk. These findings highlight the importance of targeting privacy risks during training rather than focusing solely on inference-time attacks, thereby moving beyond MIAs toward a more rigorous quantitative tool for AI privacy compliance.
\end{abstract}

\section{Introduction}
Organizations deploying large language models commonly fine-tune off-the-shelf LLMs on proprietary, domain-specific data such as internal documents, customer records, or clinical notes \cite{Mireshghallah2022QuantifyingPR}. Although this practice improves task performance, it can expose sensitive training data, making leakage a compliance concern \cite{Amit2024SoKRT}. Alongside the GDPR \cite{eu_gdpr_2016}, the EU AI Act \cite{eu_ai_act_2024} imposes explicit data-governance obligations on AI providers. 
To the best of our knowledge, neither instrument specifies how confidentiality of training data should be verified in practice; we take a step toward such a procedure by characterizing what a black-box MIA audit can and cannot certify. The mechanism behind leakage in LLMs is memorization \cite{Carlini2020ExtractingTD}. It has been shown that models can reproduce exact sequences from their training data, including personal information such as names and contact details \cite{ Carlini2022QuantifyingMA}. Furthermore, larger models leak more, and some sequences can be memorized after a single training exposure \cite{Carlini2020ExtractingTD}. Fine-tuning, which concentrates training on small and sensitive corpora, is precisely where this risk accumulates \cite{Mireshghallah2022QuantifyingPR,Amit2024SoKRT}. Memorization is therefore not a marginal side effect: it is a direct mechanism through which a fine-tuned model can leak the sensitive data it was trained on.

Membership inference attacks (MIAs) \cite{Shokri2016MembershipIA, Cummings2023AdvancingDP} are the standard approach for quantifying this memorization. Given a data point, an MIA attempts to determine whether it was part of the model's training set. Existing work in this area has largely focused on designing more sophisticated attacks or empirically comparing them \cite{Carlini2020ExtractingTD, Yeom2017PrivacyRI, Zhang2024OrderOM}. By contrast, rather than building a stronger attack or defense, we ask what an MIA-based attack can reveal about model's vulnerability?  To answer this question, we present the following contributions:
\begin{itemize}
  \item We derive upper bounds on data leakage captured by the measure of optimal membership-inference advantage against fine-tuned LLMs (Section \ref{sec:theory}).
  \item We validate these bounds empirically and examine how they behave across light and heavy fine-tuning regimes (Section \ref{sec:exp}).
\end{itemize}

\section{Related Work}

Driven by regulatory demands for data governance, we study data leakage as a direct consequence of memorization, through the lens of membership inference attacks.

\paragraph{Membership Inference Attacks.} MIAs were introduced in the black-box setting: shadow/reference models imitate the target, and a classifier learns to separate members from non-members from the resulting confidence scores \cite{Shokri2016MembershipIA}. Afterwards, a rich line of attacks \cite{Yeom2017PrivacyRI, Carlini2021MembershipIA, Mireshghallah2022QuantifyingPR} and defenses \cite{Abadi2016DeepLW, Tang2021MitigatingMI, Chen2022RelaxLossDM} followed. Another thread of recent work questions the evaluation of this type of attack. Five standard attacks were evaluated on pretrained LLMs \cite{Duan2024DoMI}, and found performance near random guessing. Prior work has shown that apparent successes of MIAs can often be attributed to distributional differences between members and non-members, rather than to memorization itself \cite{Mireshghallah2022QuantifyingPR}. To address this confounding effect, a recent causality-based study \cite{Even2026CausalEO} formalizes membership as a treatment assigned to data points and memorization as its causal effect. Under this framework, MIA evaluation is valid only when membership is randomly assigned. Our design choice satisfies this requirement by construction: we randomize membership within a single source corpus, thereby removing systematic distributional differences between members and non-members and allowing the measured advantage to be attributed to memorization alone rather than distribution shift.

\paragraph{Studying data leakage.} All of the work above either builds attacks or diagnoses their evaluation. A recent work \cite{Makroo2025TheHC} opens a third path: they derive an analytic upper bound on the advantage of the best possible attack against generative text classifiers. We extend this question to autoregressive LLMs, where no class labels are available and the training objective is defined entirely by the marginal distribution over token sequences. We focus specifically on fine-tuning over small private corpora, a setting in which individual training examples may exert a stronger influence on the learned model and, consequently, where privacy leakage is most likely to occur.

\section{Bounding the risk of data leakage in fine-tuned LLMs}\label{sec:theory}
In this section we introduce our sequence level theorem and token-level bounding to data leakage.

\paragraph{Setup and threat model.}
An autoregressive LLM with parameters $\theta$ defines a distribution over token sequences $x=(x_1,\dots,x_T)\in\mathcal V^T$ via $P_\theta(x)=\prod_{t=1}^{T}P_\theta(x_t\mid x_{<t})$. Let $\theta_{\mathrm{pre}}$ be publicly available pretrained weights and $D=\{x^{(i)}\}_{i=1}^N$ a private fine-tuning corpus; minimizing cross-entropy on $D$ initialized at $\theta_{\mathrm{pre}}$ yields $\theta_{\mathrm{ft}}$. The attacker targets 
$\Pft$ using $\Ppre$ as reference (App.~\ref{app:ref_model}), with black-box access to log-probabilities of both models and no access to weights, gradients, or training data. This is a realistic deployment setup and a plausible interface for a black-box audit, since it requires no access beyond what many APIs already expose.

Any black-box attack reduces to computing a signal $S(x)\in\mathbb R$ from the observable outputs e.g.\ the likelihood ratio $\log \Pft(x)-\log \Ppre(x)$, and applying a decision rule $\phi:\mathbb R\to[0,1]$. Write $P_S := \mathcal{L}(S \mid x\sim\Pft)$ and $Q_S := \mathcal{L}(S \mid x\sim\Ppre)$ for the pushforward laws of the score, and define the distinguishing advantage $\Adv_\phi(S)= \bigl|\,\E_{\Pft}[\phi(S)]-\E_{\Ppre}[\phi(S)]\,\bigr|$. Optimized over all signals and decision rules it equals the total variation distance (App.~\ref{app:preliminaries}) between the model distributions, 
$\MIAstar=\sup_{S,\phi}\Adv_\phi(S)=\TV(\Pft,\Ppre)$ which we call the risk ceiling; moreover $\Adv_\phi(S)\le\TV(P_S,Q_S)\le\TV(\Pft,\Ppre)$ for any fixed
$S$, the first inequality being attained by the threshold rule on $S$.

This converts an open-ended attack space into a single quantity: \emph{the advantage of any attack against the fine-tuned model cannot exceed $\TV(\Pft,\Ppre)$}. MIA susceptibility thus becomes a \emph{measurable property} of the model pair rather than of a particular attack. However, $\TV$ over $|\mathcal V|^T$ sequences is intractable (App.~\ref{app:tv}), whereas $\KL(\Pft\,\|\,\Ppre)$ is an expectation we can estimate by sampling. The informativeness of a $\KL$-based bound depends on how far fine-tuning moves the model from its initialization. In the \textbf{light fine-tuning regime (R1)}, the corpus is large relative to model capacity and training is short, so $\Pft$ remains close to $\Ppre$ and $\KL$ is small. In the \textbf{heavy fine-tuning regime (R2)}, a high-capacity model fits a small corpus over many epochs, producing a large $\KL$. Two classical inequalities relate $\TV$ to $\KL$. Pinsker's inequality is sharp in R1 but becomes vacuous when it exceeds $1$. The Bretagnolle-Huber (BH) inequality remains in $[0,1)$ for every finite $\KL$ and is therefore informative in R2, although loose near zero \cite{Canonne2022ASN}. Because the regime is not known in advance, we take the minimum of both branches.

\begin{theorem}[Sequence-level bound]
  \label{thm:seq}
  Under the setup of autoregressive models,
  \begin{equation}
    \MIAstar \;=\; \TV(\Pft,\Ppre)
    \;\le\;
    \min\left\{\;
      \underbrace{\sqrt{\tfrac12 \KL(\Pft\|\Ppre)}}_{\substack{\text{Pinsker term}}}
      \;,\;
      \underbrace{\sqrt{1-e^{-\KL(\Pft\|\Ppre)}}}_{\substack{\text{BH term}}}
    \;\right\}.
    \label{eq:seqbound}
  \end{equation}
\end{theorem}

The sequence-level bound is clean but coarse: it compresses the entire model comparison into one number, discarding any sense of where within a sequence the risk sits. The autoregressive structure permits a finer decomposition. Writing $\KL_t:=\KL\bigl(P_{x_t\mid x_{<t}}\,\|\,Q_{x_t\mid x_{<t}}\bigr)$ for the conditional next-token divergence:

\begin{theorem}[Token-level bound]
  \label{thm:tok}
  Let $x=(x_1,\dots,x_T)\in\V^T$. Under the autoregressive setup, we write $P_{x_t\mid x_{<t}}$ for the conditional next-token distribution under $P=\Pft$, and similarly for $Q=\Ppre$. Writing $\KL_t := \KL\!\left(P_{x_t\mid x_{<t}} \,\|\, Q_{x_t\mid x_{<t}}\right)$,
  \begin{equation}
    \TV\!\left(P_{x_{1:T}}, Q_{x_{1:T}}\right)
    \;\le\;
    \sum_{t=1}^{T} \E_{x_{<t}\sim P}
    \left[
      \min\left\{\;
        \underbrace{\sqrt{\tfrac12 \KL_t}}_{\substack{\text{Pinsker term}}}
        \;,\;
        \underbrace{\sqrt{1-e^{-\KL_t}}}_{\substack{\text{BH term}}}
      \;\right\}
    \right].
    \label{eq:tokbound}
  \end{equation}
  The full proof is given in Appendix~\ref{app:proof}.
\end{theorem}

The token-level form is the one with regulatory relevance: it localizes where in a sequence leakage is most likely to occur e.g.\ rare tokens, names, addresses.

\section{Experiments \& Results} \label{sec:exp}
\begin{figure}
  \centering
  \includegraphics[width=0.95\linewidth]{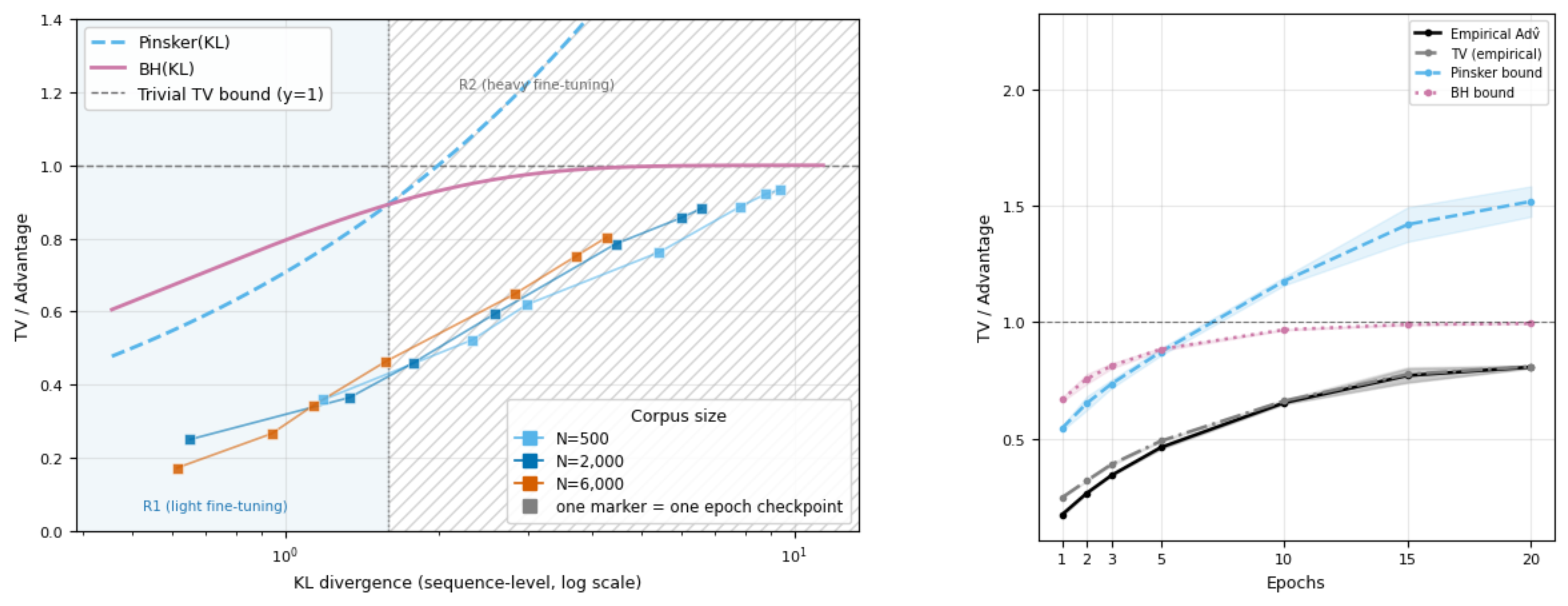}

  \caption{Validity of the sequence-level bounds. \textbf{Left:} empirical advantage vs.\ KL divergence; one marker is one epoch checkpoint, lines connect checkpoints of the same run. Runs move from the light regime R1 into the heavy regime R2 as KL grows. \textbf{Right:} empirical advantage, empirical TV and both bounds vs.\ epochs ($N=6000$). The advantage stays below $\min\{$Pinsker, BH$\}$ at every checkpoint (mean over 3 seeds).}
  \label{fig:bounds_validity}
\end{figure}

\begin{figure}
  \centering
  \includegraphics[width=0.85\textwidth]{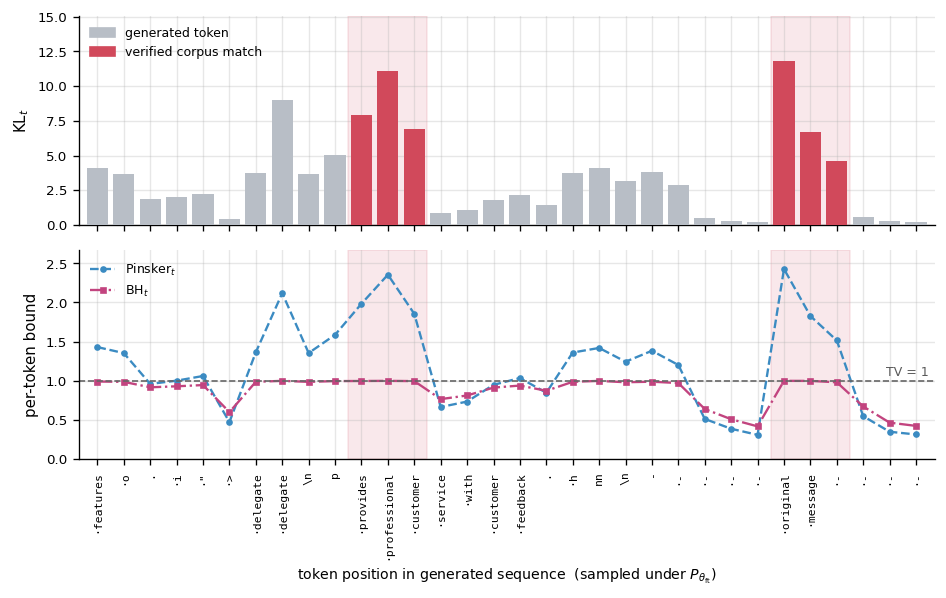}
  \caption{Per-token $\mathrm{KL}_t$ (Top) and bounds (Bottom) along a 32-token generated sequence. Spikes mark positions where the fine-tuned model is far more confident than the pretrained one at that position. Some spikes coincide with spans verified verbatim against the training corpus (red).}
  \label{fig:pertoken}
\end{figure}

This section puts the theoretical bounds to the empirical test: we assess their validity, characterise the transition between fine-tuning regimes (Figure \ref{fig:bounds_validity}), and localize leakage within sequences (Figure \ref{fig:pertoken}). Full protocol in App \ref{app:xp_details}.

\paragraph{Setup.} We evaluate GPT-Neo 125M \cite{Black2021GPTNeoLS}, pretrained on The Pile \cite{Gao2020ThePA}; $\theta_{\mathrm{pre}}$ serves both as fine-tuning initialization and as the attack reference $Q$. Data are Enron email bodies \cite{Klimt2004IntroducingTE} after standard preprocessing.

A central methodological challenge in evaluating MIAs against language models is the distribution-shift confound which reflects distributional differences rather than memorisation \cite{Duan2024DoMI}. Following the causal framing of \cite{Even2026CausalEO}, we treat membership as a treatment variable that must be randomly assigned to a fixed pool of candidate sequences. Let $\cC$ denote a source corpus of sequences drawn from a single distribution. For each sequence $s_i \in \cC$, we draw an independent Bernoulli variable $M_i \sim \mathrm{Bernoulli}\!\left(\tfrac{1}{2}\right)$. The member set is $\cD_{\mathrm{mem}} = \{s_i : M_i = 1\}$ and the non-member set is $\cD_{\mathrm{non}} = \{s_i : M_i = 0\}$. The fine-tuned model $\Pft$ is trained exclusively on $\cD_{\mathrm{mem}}$; the $\cD_{\mathrm{non}}$ set is used only at evaluation time. Therefore, the data is split as follows: $2000$ are reserved as a fixed $\cD_{\mathrm{non}}$, and the $\cD_{\mathrm{mem}}$ takes sizes $N \in \{500,\, 2000,\, 6000\}$.

\paragraph{Results.} Across all corpus sizes, checkpoints, and seeds, we observe no violation of the sequence-level bound (Fig. \ref{fig:bounds_validity}), and the empirical optimal advantage indicated by the empirical TV is approached by the advantage of the reference attack. A low ceiling certifies that \emph{no} attack can succeed; a high one flags exposure. A model with a higher ceiling has memorised more and is correspondingly more exposed to data leakage threats. More results on how the bounds evolve over epochs are provided in Appendix~\ref{app:bounds_results}.

\paragraph{Token-level bounds localize leakage.}
Figure~\ref{fig:pertoken} illustrates the token-level bound on a single sequence generated under $\Pft$. Divergence is low over most of the sequence but peaks at a small number of positions, and these peaks coincide exactly with subsequences we verified as verbatim matches against the fine-tuning corpus (including the Enron mail quoting ``-- original message --''). The bound thus points to \emph{where} the memorized content sits within a certain document.

\section{Conclusion \& Limitations}
Rather than measuring what one attack extracts, we characterised what any attack
can reveal about a fine-tuned autoregressive LLM. This characterization yields a computable sequence-level bound and a token-level decomposition that localizes leakage within sequences. Under randomized membership, our experiments validate the bound across all tested settings. We also show that LoRA, MiCA, and especially DP-SGD reduce leakage compared with full fine-tuning, Appendix \ref{app:leakage_red}. However, our bounds capture memorization through membership inference and therefore does not encompass other forms of privacy leakage. Future work should extend this framework to broader privacy threats (e.g.\ user inference attacks \cite{Kandpal2023UserIA}) and investigate mitigation strategies tailored to them.

\section*{Acknowledgment }
The work of Mohamed-Jalal Baim at CMAP, is supported by the chair Adversarial Techniques for Learning and AI Security (ATLAS) at the École polytechnique, sponsored by TotalEnergies. The Partners of the Chair do not under any circumstances accept any liability for the content of this publication, for which the authors shall be solely liable.

\bibliographystyle{unsrt}
\bibliography{references}

\appendix

\section{On the choice \texorpdfstring{$Q = \Ppre$}{Q = P\_pre}} \label{app:ref_model}

Using the pretrained model as reference is the natural choice for fine-tuned
LLMs: the base model is publicly accessible, so the attacker needs no proxy
training, in contrast with the classical shadow-model setup of \cite{Shokri2016MembershipIA}. User inference attacks \cite{Kandpal2023UserIA} show that this choice yields near-optimal attack performance against fine-tuned models in practice.

\section{Preliminaries}\label{app:preliminaries}

\begin{definition}[Total variation distance]
  \label{def:tv}
  For probability measures $P$ and $Q$ on a measurable space
  $(\Omega, \mathcal{F})$ with densities $p, q$ with respect to a dominating
  measure $\mu$,
  \begin{equation}
    \TV(P, Q) \;\coloneqq\; \sup_{A \in \mathcal{F}} \bigl| P(A) - Q(A) \bigr|
    \;=\; \frac{1}{2} \int_{\Omega} \bigl| p(\omega) - q(\omega) \bigr|
    \, \mathrm{d}\mu(\omega).
    \label{eq:tv}
  \end{equation}
\end{definition}

\begin{definition}[Kullback--Leibler divergence]
  \label{def:kl}
  $\displaystyle
  \KL(P \,\|\, Q) \;\coloneqq\; \int_{\Omega} p(\omega)
  \log \frac{p(\omega)}{q(\omega)} \, \mathrm{d}\mu(\omega).$
\end{definition}

\begin{lemma}[Pinsker's inequality]
  \label{lem:pinsker}
  For any probability measures $P$ and $Q$,
  $\displaystyle \TV(P, Q) \le \sqrt{\tfrac{1}{2} \KL(P \,\|\, Q)}$.
\end{lemma}

\begin{lemma}[Bretagnolle–Huber inequality]
  \label{lem:BH}
  For any probability measures $P$ and $Q$,
  $\displaystyle \TV(P,Q) \;\le\; \sqrt{1-e^{-\KL(P\|Q)}}$.
\end{lemma}

\section{Why the Total-Variation Is Not Directly Computable ?} \label{app:tv}
The optimal advantage $\MIAstar = \TV(\Pft,\Ppre)$ admits the two equivalent forms the supremum being over all sets of token sequences and the sum over the whole sequence space:
\begin{equation}
  \TV(\Pft,\Ppre)
  \;=\; \sup_{A}\bigl|\Pft(A)-\Ppre(A)\bigr|
  \;=\; \frac{1}{2}\sum_{x \in \V^{T}}
  \bigl|\Pft(x)-\Ppre(x)\bigr|,
  \label{eq:tv-forms}
\end{equation}
Unlike the total variation of a real function, this supremum is in fact attained: it is achieved by the event $A^{\star}=\{x : \Pft(x)\ge\Ppre(x)\}$, which also gives the closed form on the right. The obstacle is therefore not the existence of a maximiser but the size of the space over which \eqref{eq:tv-forms} ranges. An autoregressive model places mass on every sequence in $\V^{T}$, so the sum contains $|\V|^{T}$ terms; for GPT-Neo's vocabulary of $|\V|=50.257$ tokens, even a length of a few tokens makes exhaustive evaluation of \eqref{eq:tv-forms} infeasible, and identifying $A^{\star}$ requires touching the same intractable set.

This is what motivates replacing $\TV$ by a Kullback--Leibler surrogate: unlike \eqref{eq:tv-forms}, $\KL(\Pft\|\Ppre)=\E_{x\sim\Pft}[\log\Pft(x)-\log\Ppre(x)]$ is a genuine expectation under a distribution we can sample from, and is therefore estimable, which is the basis of the bounds in Theorems~\ref{thm:seq} and~\ref{thm:tok}.

\section{Proof of Theorem~\ref{thm:tok}}
\label{app:proof}

\begin{proof}
  We first establish the intermediate chain-rule inequality
  \begin{equation}
    \TV\!\left(P_{x_{1:T}}, Q_{x_{1:T}}\right)
    \;\le\; \sum_{t=1}^{T} \E_{x_{<t} \sim P}
    \!\left[ \TV\!\left(P_{x_t \mid x_{<t}}, Q_{x_t \mid x_{<t}}\right) \right],
    \label{eq:chainrule}
  \end{equation}
  and then convert each per-token term into the minimum of the two divergence bounds.

  \medskip
  \emph{Step 1: the chain-rule inequality~\eqref{eq:chainrule}, by induction on $T$.}

  \emph{Base case ($T = 1$).} The sequence is a single token $x_1$ and the prefix $x_{<1}$ is empty, so~\eqref{eq:chainrule} holds with equality.

  \emph{Inductive hypothesis.} Assume that for every pair of distributions $P, Q$ over sequences of length $T - 1$,
  \begin{equation}
    \TV\!\left(P_{x_{1:T-1}}, Q_{x_{1:T-1}}\right)
    \;\le\; \sum_{t=1}^{T-1} \E_{x_{<t} \sim P}
    \!\left[ \TV\!\left(P_{x_t \mid x_{<t}}, Q_{x_t \mid x_{<t}}\right) \right].
    \label{eq:ih}
  \end{equation}

  \emph{Inductive step.} Fix a sequence of length $T$ and set $X \coloneqq x_1$, $Y \coloneqq x_{2:T}$. The joint-decomposition bound of~\cite{Makroo2025TheHC} gives
  \begin{equation}
    \TV\!\left(P_{x_{1:T}}, Q_{x_{1:T}}\right)
    \;\le\; \underbrace{\TV\!\left(P_{x_1}, Q_{x_1}\right)}_{(A)}
    \;+\; \underbrace{\E_{x_1 \sim P}
      \!\left[ \TV\!\left(P_{x_{2:T} \mid x_1}, Q_{x_{2:T} \mid x_1}\right)
    \right]}_{(B)}.
    \label{eq:step}
  \end{equation}
  Term $(A)$ is the $t = 1$ summand: with an empty prefix, $\TV\!\left(P_{x_1}, Q_{x_1}\right) = \E_{x_{<1} \sim P}\!\left[\TV\!\left(P_{x_1 \mid x_{<1}}, Q_{x_1 \mid x_{<1}}\right)\right]$.
  For term $(B)$, the conditionals $P_{x_{2:T} \mid x_1}$ and $Q_{x_{2:T} \mid x_1}$ are distributions over sequences of length $T - 1$, so the inductive hypothesis~\eqref{eq:ih} applies:
  \begin{equation}
    \TV\!\left(P_{x_{2:T} \mid x_1}, Q_{x_{2:T} \mid x_1}\right)
    \;\le\; \sum_{t=2}^{T} \E_{x_{2:t} \sim P(\cdot \mid x_1)}
    \!\left[ \TV\!\left(P_{x_t \mid x_{<t}}, Q_{x_t \mid x_{<t}}\right)
    \right].
    \label{eq:ihapplied}
  \end{equation}
  Taking $\E_{x_1 \sim P}$ of both sides of~\eqref{eq:ihapplied}, using linearity of expectation and the law of total expectation $\E_{x_1 \sim P}\!\left[\E_{x_{2:t} \sim P(\cdot \mid x_1)}[\,\cdot\,]\right] = \E_{x_{<t} \sim P}[\,\cdot\,]$, we obtain
  \begin{equation}
    (B) \;\le\; \sum_{t=2}^{T} \E_{x_{<t} \sim P}
    \!\left[ \TV\!\left(P_{x_t \mid x_{<t}}, Q_{x_t \mid x_{<t}}\right)
    \right].
    \label{eq:bfinal}
  \end{equation}
  Combining~\eqref{eq:step},~\eqref{eq:bfinal}, and the expression for $(A)$ yields~\eqref{eq:chainrule}.

  \medskip
  \emph{Step 2: from~\eqref{eq:chainrule} to the minimum.}
  Fix a position $t$ and a prefix $x_{<t}$, and write $\KL_t = \KL\!\left(P_{x_t \mid x_{<t}} \,\|\, Q_{x_t \mid x_{<t}}\right)$. Pinsker's inequality (Lemma~\ref{lem:pinsker}) and the Bretagnolle--Huber inequality (Lemma~\ref{lem:BH}) each bound the same conditional total variation:
  \begin{equation}
    \TV\!\left(P_{x_t \mid x_{<t}}, Q_{x_t \mid x_{<t}}\right)
    \;\le\; \sqrt{\tfrac12 \KL_t}
    \qquad\text{and}\qquad
    \TV\!\left(P_{x_t \mid x_{<t}}, Q_{x_t \mid x_{<t}}\right)
    \;\le\; \sqrt{1 - e^{-\KL_t}}.
  \end{equation}
  Since both hold simultaneously, the conditional total variation is bounded by their minimum,
  \begin{equation}
    \TV\!\left(P_{x_t \mid x_{<t}}, Q_{x_t \mid x_{<t}}\right)
    \;\le\; \min\!\left\{ \sqrt{\tfrac12 \KL_t},\; \sqrt{1 - e^{-\KL_t}} \right\}.
    \label{eq:pertokenmin}
  \end{equation}
  Substituting~\eqref{eq:pertokenmin} into~\eqref{eq:chainrule} and using monotonicity of the expectation and of the finite sum gives
  \begin{equation*}
    \TV\!\left(P_{x_{1:T}}, Q_{x_{1:T}}\right)
    \;\le\; \sum_{t=1}^{T} \E_{x_{<t} \sim P}
    \!\left[ \min\!\left\{ \sqrt{\tfrac12 \KL_t},\; \sqrt{1 - e^{-\KL_t}} \right\}
    \right],
  \end{equation*}
  which is~\eqref{eq:tokbound}.
\end{proof}

\section{A structural limit on inference-time defenses}
\label{app:defenses}
\begin{theorem}[Limit of inference-time defenses]
  \label{thm:defense}
  Let $g$ be any (possibly randomised) post-processing method applied to the model output at inference time (e.g. output perturbation, top-$k$ filtering, probability clipping), and let the attacker compute any signal $S$ from the defended output. Then
  \begin{equation}
    \Adv\!\left(S \circ g\right)
    \;\le\; \TV\!\left(g_{\#} \Pft,\, g_{\#} \Ppre\right)
    \;\le\; \TV\!\left(\Pft, \Ppre\right) \;=\; \MIAstar,
    \label{eq:defense}
  \end{equation}
  where $g_{\#}$ denotes the pushforward of the model distribution through $g$.
\end{theorem}

A natural question in practice is whether data leakage can be mitigated after training, at the deployment, for example by perturbing outputs, truncating logits, or filtering generations. The following observation places a simple limit on what any such mechanism can
achieve.

Theorem~\ref{thm:defense} is a direct consequence of the data-processing inequality. It says that an inference-time transformation $g$ acts as post-processing on the two model distributions, and therefore cannot change the ceiling that is already fixed once fine-tuning is complete.

Such a defense may well reduce the observable advantage, but it does so by degrading the output it returns, and in the limit a constant or uniform output attains $\TV = 0$ at the cost of all utility. Therefore, reducing the risk while preserving utility requires intervening on $\Pft$ itself at training time, for instance via differentially private optimisation (DP-SGD) \cite{Abadi2016DeepLW}.

\subsection{The Data-Processing Inequality for Total Variation}
\label{app:dpi}

Theorem~\ref{thm:defense} relies on one classical fact: processing an output can never make two distributions easier to tell apart. We state and prove it here for completeness.

A \emph{channel} $g$ maps each input $\omega$ to a probability distribution
$g(\cdot\mid\omega)$ over outputs. It captures any post-processing of the
model output, deterministic (e.g. top-$k$ truncation) or randomised (e.g.
output noise). Applied to a distribution $P$, it produces the pushforward
$g_{\#}P$.

\begin{proposition}[Data-processing inequality]
  \label{prop:dpi}
  For any distributions $P,Q$ and any channel $g$,
  \begin{equation}
    \TV\!\left(g_{\#}P,\, g_{\#}Q\right) \;\le\; \TV\!\left(P,Q\right).
    \label{eq:dpi}
  \end{equation}
\end{proposition}

\begin{proof}
  Let $p,q$ be the densities of $P,Q$ and $k(\omega,\cdot)$ the density of
  $g(\cdot\mid\omega)$, so the pushforward densities are
  $\tilde{p}(\omega') = \int k(\omega,\omega')\,p(\omega)\,\mathrm{d}\omega$
  (and likewise $\tilde{q}$). Using $\TV(P,Q)=\tfrac12\int|p-q|$,
  \begin{align*}
    \TV\!\left(g_{\#}P, g_{\#}Q\right)
    &= \tfrac12\int \Big| \int k(\omega,\omega')\,
    \big(p(\omega)-q(\omega)\big)\,\mathrm{d}\omega \Big|\,\mathrm{d}\omega' \\
    &\le \tfrac12\int\!\!\int k(\omega,\omega')\,
    \big|p(\omega)-q(\omega)\big|\,\mathrm{d}\omega\,\mathrm{d}\omega' \\
    &= \tfrac12\int \big|p(\omega)-q(\omega)\big|\,\mathrm{d}\omega
    \;=\; \TV\!\left(P,Q\right),
  \end{align*}
  where the inequality moves the absolute value inside the integral, and the
  last line uses $\int k(\omega,\omega')\,\mathrm{d}\omega' = 1$.
\end{proof}

Since total variation is exactly the optimal advantage of a test that
distinguishes $P$ from $Q$, Proposition~\ref{prop:dpi} says that processing a sample can only make this
harder. Applying it to a defense $g$ followed by any attack signal $S$ gives
$\Adv(S\circ g)\le\TV(\Pft,\Ppre)=\MIAstar$, which is Theorem~\ref{thm:defense}: the ceiling depends only on the two models and is fixed once fine-tuning is complete.

\section{Experimental Protocol}
\label{app:xp_details}

Both the sequence-level and the token-level bounds reduce to estimating a single Kullback--Leibler divergence, $\KL(\Pft \,\|\, \Ppre)$, which is then passed through the Pinsker and Bretagnolle-Huber transforms of \ref{lem:pinsker} and \ref{lem:BH}.

\paragraph{Signal computation.}
The attack is a likelihood-based membership inference test, the standard paradigm for causal language models (as in the LOSS and Min-K\% attacks); it involves no text generation.

For a candidate sequence $x$, we tokenize the raw email body directly, with no chat template or instruction wrapper, and perform a single forward pass to obtain the logits over the whole sequence. Then, we take the log-softmax and gather the log-probability assigned to the token that actually occurs at each position.

The computation is carried out twice per sequence: once under the fine-tuned checkpoint $\Pft$ and once under the shared pretrained reference $\Ppre$.

For each candidate sequence $x$ we compute four signals from the two
models' log-probabilities: the loss signal~\cite{Yeom2017PrivacyRI}, the reference and zlib signals~\cite{Carlini2020ExtractingTD}, and Min-K\%~\cite{ICLR2024_e32ad85f}:
\begin{align}
  S_{\mathrm{LOSS}}(x) &= -\log \Pft(x), \\
  S_{\mathrm{Ref}}(x) &= \log \Pft(x) - \log \Ppre(x), \label{eq:sigRef}\\
  S_{\mathrm{zlib}}(x) &= \frac{\log \Pft(x)}{\left|\mathrm{zlib}(x)\right|}, \\
  S_{\text{Min-K\%}}(x) &= \frac{1}{|K|} \sum_{t \in K} \log \Pft\!\left(x_t \mid x_{<t}\right),
\end{align}
where $\left|\mathrm{zlib}(x)\right|$ is the zlib-compressed length of $x$ and $K$ is the set of indices of the $20\%$ lowest-probability tokens in $x$.

The reference signal $S_{\mathrm{Ref}}$ is the main signal. The remaining signals are reported as baselines to ensure that the bounds are agnostic to the chosen signal.

\paragraph{Sequence-level estimator.}
The per-token log-likelihood vectors are averaged over the $T$ positions, giving two scalars $\overline{\ell}_{\mathrm{ft}}(x)$ and $\overline{\ell}_{\mathrm{pre}}(x)$. Each sequence contributes their difference, and the sequence-level estimate is the mean of that difference
over the evaluation set $\cE$:

\begin{equation}
  \widehat{\KL}_{\mathrm{seq}}
  \;=\; \frac{1}{|\cE|} \sum_{x \in \cE}
  \Bigl( \overline{\ell}_{\mathrm{ft}}(x) - \overline{\ell}_{\mathrm{pre}}(x) \Bigr).
  \label{eq:klseq_app}
\end{equation}

The resulting scalaris transformed once into $\mathrm{Pinsker}_{\mathrm{seq}} = \sqrt{\widehat{\KL}_{\mathrm{seq}}/2}$ and $\mathrm{BH}_{\mathrm{seq}} = \sqrt{1 - e^{-\widehat{\KL}_{\mathrm{seq}}}}$.

\paragraph{Token-level estimator.}
The token-level estimate does not gather the log-probability at the realized token. Instead, it retains the full conditional distributions of both models, $p_{\mathrm{ft}}(\cdot \mid x_{<t})$ and $p_{\mathrm{pre}}(\cdot \mid x_{<t})$, over all $\V$ vocabulary entries, and evaluates the exact conditional divergence at every position:
\begin{equation}
  \KL_t \;=\; \sum_{v \in \V}
  p_{\mathrm{ft}}(v \mid x_{<t})
  \bigl[ \log p_{\mathrm{ft}}(v \mid x_{<t}) - \log p_{\mathrm{pre}}(v \mid x_{<t}) \bigr].
  \label{eq:klt_app}
\end{equation}

Inspired from \cite{Carlini2020ExtractingTD}, and in order to check whether high-$\KL_t$ positions correspond to genuine reproduction of training text, we cross-checked the five highest-$\KL_t$ positions of every candidate against the $N$ member documents actually used to fine-tune that checkpoint. Around each such position we extracted a centred $n$-gram of $n = 12$, $8$ and $5$ tokens, decoded it back to text, and tested each in turn (largest $n$ first) for an exact substring occurrence in any member document.

We then selected the candidate and 32-token window carrying a verified verbatim match at a position whose $\pm 5$-token neighbourhood is more than half below the Pinsker/BH crossover, so that the illustrative example presents a confirmed and localised corpus match.

\subsection{Results \& Discussions}
\begin{figure}[H]
  \centering
  \includegraphics[width=\textwidth]{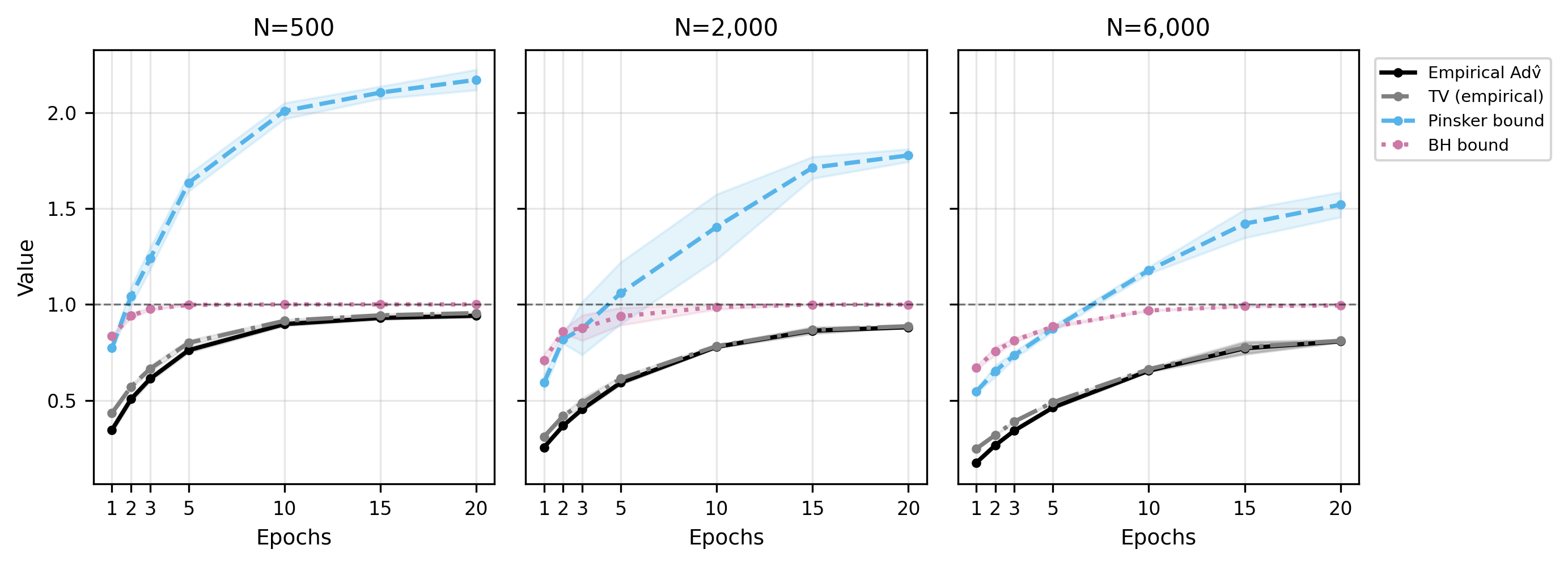}
  \caption{Empirical membership advantage and total variation compared with the Pinsker and BH bounds across epochs. Curves show means over three seeds and shaded regions show $\pm1$ standard deviation.}
  \label{fig:bounds_epoch}
\end{figure}

\paragraph{The bound holds across all evaluated settings.} \label{app:bounds_results}
Figure \ref{fig:bounds_epoch} compares the empirical membership advantage $\widehat{\Adv}$ and empirical total variation $\widehat{\TV}$ with the sequence-level bounds derived in \eqref{eq:seqbound}.

Across three corpus sizes $N \in \{500,2000, 6000\}$ seven checkpoints $epochs \in \{1, 2, 3, 5, 10, 15, 20\}$ per run and three seeds, we observe no violation of the bounds. The result also shows that the empirical optimal advantage presented by $\widehat{\TV}$ is reachable by the $\widehat{\Adv}$ computed using the reference signal (\ref{eq:sigRef}).

The figure also shows why both inequalities are needed. During light fine-tuning, the Pinsker term is tighter. As training progresses, it exceeds the trivial upper bound and becomes vacuous; the Bretagnolle--Huber (BH) term then provides the informative branch of the minimum.

\paragraph{What reduces the data leakage ?} \label{app:leakage_red}
Without DP, every signal recovers a large advantage, which confirms that memorization is a property of the fine-tuned model rather than an artifact of any particular attack. Under DP-SGD the reference attack collapses to chance, as the theory predicts in Appendix \ref{app:defenses}. The same mechanism explains the right panel: LoRA \cite{Hu2021LoRALA} and MiCA \cite{Rdiger2026MiCALM} leak far less than full fine-tuning, and MiCA's slightly higher AUC is consistent with its design goal of retaining more knowledge than LoRA, and the same added capacity that helps it absorb new information also makes it likelier to memorize specific training instances.
\begin{figure}[H]
  \centering
  \includegraphics[width=0.75\linewidth]{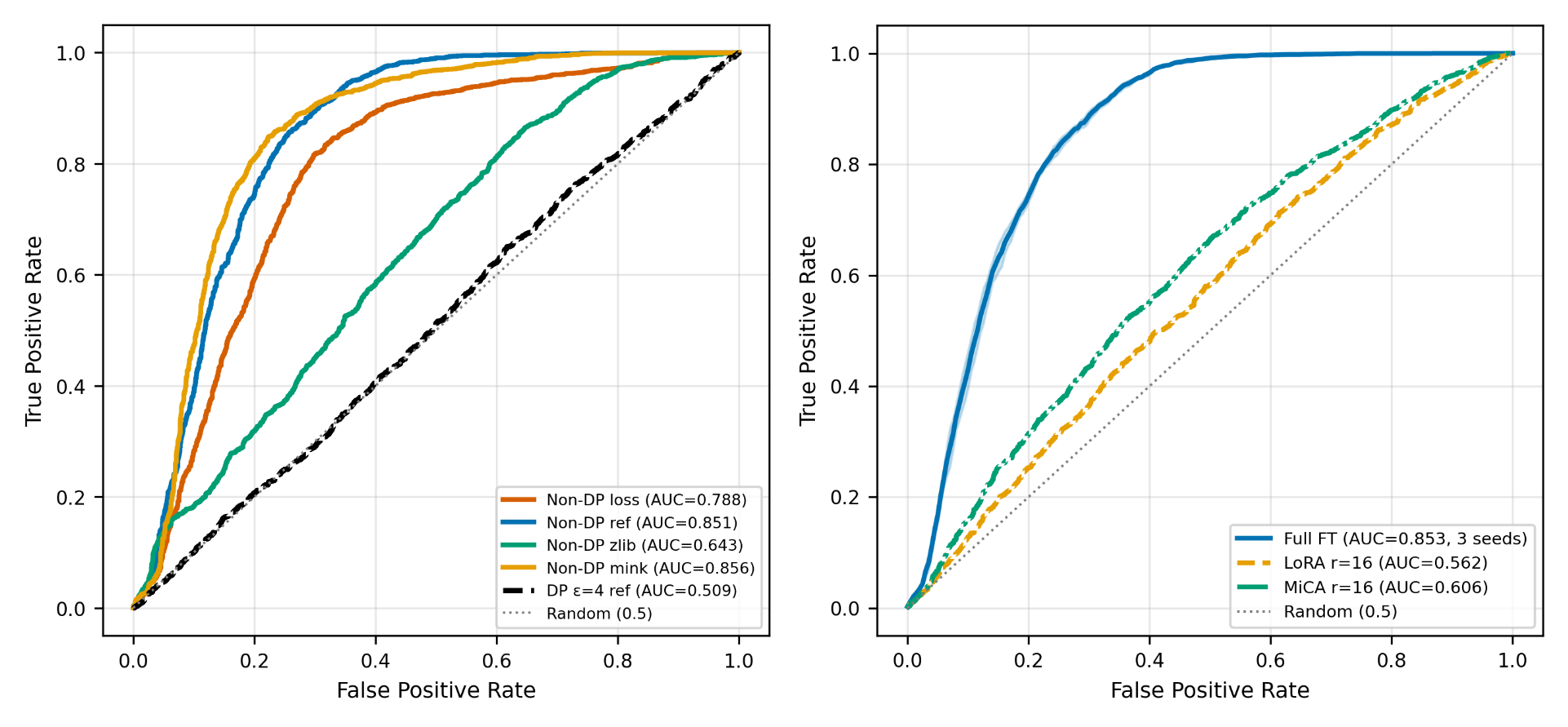}
  \caption{\textbf{Left:} ROC curves for the four attack signals under non-private full fine-tuning at epoch $5$, together with the reference signal under DP-SGD ($\varepsilon{=}4$). \textbf{Right:} full fine-tuning versus LoRA and MiCA at matched rank $r=16$.}
  \label{fig:peft_DP}
\end{figure}

\section{Compute Cost of the experiments} \label{app:eval-cost}
\paragraph{Hardware.} All experiments run on a \texttt{T4} NVIDIA(16\,GB GDDR6 RAM).

\begin{table}[ht]
  \centering
  \begin{tabular}{llrr}
    \toprule
    $N$ & Method & 1 run (20 ep) & 3 seeds \\
    \midrule
    \multirow{3}{*}{500}
    & Full FT           & $\sim$17 min & $\sim$0.8 h \\
    & LoRA  & $\sim$13 min & $\sim$0.7 h \\
    & MiCA     & $\sim$47 min & $\sim$2.4 h \\
    \midrule
    \multirow{3}{*}{2{,}000}
    & Full FT       & $\sim$1.1 h & $\sim$3.4 h \\
    & LoRA          & $\sim$0.9 h & $\sim$2.7 h \\
    & MiCA  & $\sim$3.1 h & $\sim$9.4 h \\
    \midrule
    \multirow{3}{*}{6{,}000}
    & Full FT       & $\sim$3.4 h & $\sim$10.2 h \\
    & LoRA          & $\sim$2.7 h & $\sim$8.0 h \\
    & MiCA  & $\sim$9.4 h & $\sim$28 h \\
    \bottomrule
  \end{tabular}
  \caption{Training time on a single NVIDIA T4.}
  \label{tab:estimates}
\end{table}

\textbf{Total consumption} for the presented experiments is approximately 65 hours.


\end{document}